\documentclass[draft]{agujournal2019}
\usepackage{url} 
\usepackage{lineno}
\usepackage[inline]{trackchanges} 
\usepackage{soul}
\usepackage{natbib}
 \usepackage{graphicx}
 \usepackage{amsmath}

\draftfalse

\journalname{Geophysical Research Letters}

\begin{document}

%
%


\title{Evaluation of Southern Ocean mesoscale air-sea coupling in two high-resolution models}

\authors{Jan-Hendrik Malles\affil{1}, Katja Weigel\affil{1}, Gian Giacomo Navarra \affil{2,3}, Veronika Eyring\affil{2,3}}

\affiliation{1}{University of Bremen, Institute of Environmental Physics (IUP), Bremen, Germany}
\affiliation{2}{University of T\"ubingen, connAIx Research School for Applied AI, Heilbronn, Germany}
\affiliation{3}{University of T\"ubingen, T\"ubingen AI Center, T\"ubingen, Germany}





\correspondingauthor{Katja Weigel}{weigel@iup.physik.uni-bremen.de}



\begin{keypoints}
    \item Two eddy-resolving models show tighter mesoscale air-sea coupling than satellite products, though observational limits may play a role.
    \item Both models simulate higher sea surface temperature variance and stronger alignment with sea surface height than satellite products.
    \item Capturing mesoscale air-sea coupling may require model improvements and higher-resolution satellite data to constrain them.
\end{keypoints}

%
%

%

\begin{abstract}
Eddy-resolving Earth system models provide a detailed representation of ocean mesoscale dynamics. However, the ocean-atmosphere coupling still presents a source of uncertainty. This study investigates the causal and spatial structure of Southern Ocean mesoscale air-sea coupling in high-resolution simulations of IFS-FESOM and ICON. Both models exhibit stronger temporal and spatial coupling at the mesoscale than satellite observations, though the observations' effective resolutions may contribute to this discrepancy. Additionally, the models exhibit lower eddy kinetic energy and weaker summer surface heat mixing efficiency alongside inflated sea surface temperature variance, potentially impairing how effectively they redistribute heat. We hypothesize that these differences to observations reflect unresolved sub-grid variability and excessive numerical dissipation. Our results suggest that capturing realistic mesoscale air-sea coupling may require stochastic parameterizations alongside higher-resolution satellite observations to constrain them.
\end{abstract}

\section*{Plain Language Summary}
Modern climate models simulate ocean eddies in unprecedented detail, yet how accurately the atmosphere responds to these features remains an open question. This study compares how strongly the ocean and atmosphere interact at regional scales in two high-resolution climate models versus satellite observations. We find that the models simulate stronger ocean-atmosphere coupling and larger surface temperature variations than satellite data, although limitations in how finely current satellites can resolve small ocean features may partly explain this gap. In addition, the models show weaker eddy motion and a closer alignment between ocean currents and surface temperatures during summer, suggesting that heat is mixed less effectively. We hypothesize that these differences arise because high-resolution models still miss chaotic, small-scale motions that occur in nature. Therefore, increasing grid resolution alone may not fully capture real-world ocean-atmosphere interactions. Our findings suggest that combining high-resolution models with chance-based (stochastic) methods—and testing them against sharper, next-generation satellite observations—could help improve how climate models represent the exchange of heat and momentum between the sea and the air.

%
%

%


%
%
%
%

\section{Introduction}

Anthropogenic climate change is now taking place at unprecedented speed, implying an urgent need to understand the Earth system's dynamics in order to project the trajectory it is following \citep{Foster_2026}. Numerical Earth system models (ESMs) are an essential tool for this, but they struggle to capture the complex and chaotic nature of the Earth system. This is because small-scale turbulence cannot be resolved by typical climate models with spatial resolutions of 1-2$^{\circ}$. While it is suspected that biases compared to observations can be reduced by increasing the resolution, this is not guaranteed, as models are generally tuned to a certain configuration and changing the resolution requires retuning or even a change in parameterizations \citep{MorenoChamarro_2022}.

One important aspect of the climate system, which is also a source of uncertainty, is the interaction between the ocean and the atmosphere. Air-sea interactions are fundamental drivers of the Earth's climate system, regulating the exchange of heat, momentum, and carbon between the two realms. Hence, the ability of numerical models to correctly represent air-sea interactions is a prerequisite for reliable climate projections. While lower resolution models treat the ocean as a more passive responder, modern high-resolution models facilitate a more complex, two-way coupling, as they start to resolve the oceanic mesoscale. On this scale, oceanic features such as eddies actively modify the boundary layer of the atmosphere, influencing regional cloud and precipitation patterns as well as the rate of oceanic heat uptake \citep{Seo_2023, Bishop_2017, Villas_Boas_2015, Frenger_2013}. Consequently, representing these interactions is critical for model fidelity, since if a high-resolution model fails to accurately simulate how oceanic mesoscale anomalies are coupled to the atmosphere, it risks misrepresenting the global energy (or carbon) budget while still consuming large amounts of computing power.

In the last few years great progress has been made in enhancing ESMs spatial resolution capabilities, leading to the development of (ocean) eddy-resolving ESM (ER-ESMs). Models start to permit the formation of ocean eddies at a horizontal resolution of $\sim$0.25$^{\circ}$. However, an important distinction in high-resolution modeling is the difference between structural complexity and dynamical chaos. While ER-ESMs successfully resolve the morphology of mesoscale features, the mere existence of these structures does not guarantee a realistic representation of the ocean mesoscale's influence on the atmosphere. In the real climate system, small-scale turbulence acts as a transmitter of entropy, ensuring a degree of stochastic decoupling where the atmosphere retains an autonomous variability despite the underlying oceanic forcing on the mesoscale \citep{Laurindo_2022, Laurindo_2018, Edholm_2025}. Since even ER-ESMs with a resolution of 0.1$^{\circ}$ cannot resolve all turbulent processes, they tend to omit this essential source of entropy, leading to higher predictability but lower internal variability \citep{Franzke_2014}. Moreover, submesoscales are important for the coupling of the surface ocean to deeper layers \citep{Ferrari_2011, Klein_2019}. Hence, despite their improved representation of mesoscale ocean dynamics, higher fidelity of such models compared to lower-resolution models cannot be assumed a priori.

To address this issue, the mesoscale air-sea interactions of two distinct ER-ESMs are evaluated using causal discovery and effect approaches, with satellite data for comparison, over the years 1993 to 2014 (see Table S1). In the article we have focused on the area of 30$^{\circ}$W - 60$^{\circ}$E and 35$^{\circ}$S - 60$^{\circ}$S, which includes the Agulhas region where strong mesoscale eddy activity is expected, but also contains more polar regions. Specifically, we use the PCMCI+ \citep[Peter and Clark Momentary Conditional Independence; ][]{Runge_2020} algorithm to determine the causal connections of five variables that are deemed important for the mesoscale air-sea coupling based on \citet{Frenger_2013}: sea surface temperature (SST), sea surface height (SSH), near-surface wind speed, net upward heat flux (NHF), and cloud fractional cover (CFC). Furthermore, we determine the discovered causal links' effect strength using Wright path coefficients (see \citet{Fons_2023}). Combining this with spatial analysis methods we find that the models exhibit stronger temporal and spatial coupling of the ocean and the atmosphere at the mesoscale compared to the satellite products.

The results point to a contemporaneous modeling dilemma: while increasing resolution enhances structural fidelity by resolving mesoscale morphology at a high computational cost, it still risks a lack of dynamical fidelity by omitting or misrepresenting sub-grid scale turbulence or other processes. A lack of chaotic (or stochastic) properties of the individual realms, as well as in their coupling, can lead to an overly deterministic behavior. Deficiencies in representing the mesoscale air-sea coupling might have implications for the fidelity of climate projections in terms of the Earth system's heat (or carbon) budget \citep{Morrison_2013, Villas_Boas_2015, Yuan_2025}. Our results point toward improving the dynamical representation of mesoscale air-sea coupling by, for instance, introducing scale-aware stochastic parameterizations.

\section{Data}

\subsection{Models}
The model simulations analyzed in this study were conducted within the framework of the European Eddy-Rich ESMs (EERIE) project, which focuses on developing ER-ESMs featuring a coupled architecture with horizontal resolutions of approximately 10 km in the atmosphere and 5 km in the ocean. Adhering to the HighResMIP protocol, both the control and historical integrations were initialized from a 40-year spin-up simulation performed under constant 1950 climate conditions. Here, the historical simulations from 1993 to 2014 are used. In EERIE, the icosahedral non‐hydrostatic (ICON) model setup is based on the Sapphire configuration \citep{Hohenegger_2023}, and the Integrated Forecasting System - Finite-Element/volumE Sea ice-Ocean Model (IFS-FESOM) setup is based on the one described in \citep{Ghosh_2026}. Note the data reformatted to comply with the CMOR standard \citep{Mauzey_2022}, and regridded to a 0.25$^{\circ}$ grid, is used \citep{Kroeger_2026, Ghosh_2025}.

\subsection{Observations}
\subsubsection{Net heat flux}
The J-OFURO3 (Japanese Ocean Flux Data Sets with Use of Remote Sensing Observations) version 1.1 dataset is utilized. J-OFURO3 provides a high-resolution, global estimate of surface heat fluxes and related variables, derived from a multi-satellite ensemble. The net surface heat flux in J-OFURO3 is calculated by summing all the following components: turbulent (latent and sensible) heat fluxes, net shortwave and longwave radiation fluxes. It is positive upward. For the turbulent heat fluxes, the COARE 3.0 algorithm is applied \citep{Fairall_2003}. The data is provided on a 0.25$^{\circ}$ grid with daily temporal resolution \citep{Tomita_2019, Tomita_2021}.

\subsubsection{Sea surface temperature}
The SST field provided by J-OFURO3 is an ensemble median-based estimate that blends infrared (high spatial resolution) and microwave (cloud-penetrating) satellite observational data products. It provides the basis for the NHF calculation of J-OFURO together with wind speed data constructed from 18 different microwave radiometers and scatterometer satellite data products \citep{Tomita_2019, Tomita_2021}. The data is also available with a daily temporal and 0.25$^{\circ}$ spatial resolution.

\subsubsection{Sea surface height}
To evaluate the oceanic circulation and the oceanic mesoscale eddy field, the Global Ocean Gridded L4 Sea Surface Heights product from the Copernicus Marine Service (CMEMS) in version DT2024 are used. Specifically, the absolute dynamic topography (ADT) is used, which is reconstructed by combining two fundamental components. The sea level anomaly derived from multi-mission satellite altimetry provides the time-varying part of the sea surface. The mean dynamic topography represents the time-averaged ocean circulation, calculated from a combination of satellite gravity missions (GOCE, GRACE), in-situ drifter data, and altimetry. The resulting ADT provides the total height of the sea surface relative to the geoid \citep{Copernicus_Marine_Service_2023, Kocha_2026}. The dataset is provided on a 0.125$^{\circ}$ grid with daily temporal resolution, which is conservatively regridded to 0.25$^{\circ}$.

\subsubsection{Wind speed}
As the observational wind speed product the Cross-Calibrated Multi-Platform (CCMP) Ocean Surface Wind Vector Analysis (Version 3.1) is employed. CCMP is a high-level integrated product that utilizes a Variational Analysis Method (VAM) to combine multiple data sources into a single, gap-free global grid. It integrates V-band and Ka-band microwave radiometer speeds and scatterometer wind vectors (e.g., QuikSCAT, ASCAT). The analysis is further constrained by moored buoy data and ship observations, ensuring high fidelity in coastal and open-ocean regimes. Unlike pure satellite products, CCMP uses the ERA5 reanalysis as a starting point (background field), which ensures physical consistency even in areas with sparse satellite coverage \citep{RSS_CCMP_2026, Mears_2019}. The dataset is provided at a 0.25$^{\circ}$ horizontal resolution with a 6-hourly temporal sampling. For the analysis the data is remapped to daily timesteps.

\subsubsection{Cloud fractional cover}
For cloud cover data the CLARA-A3 (CM SAF Cloud, Albedo and Surface Radiation dataset from AVHRR data - Edition 3) record is used, which is provided by the EUMETSAT Climate Monitoring Satellite Application Facility \citep[CM SAF][]{Karlsson_Dataset_2023, Karlsson_Paper_2023}. CLARA-A3 is a global climate data record based on measurements from Advanced Very High Resolution Radiometer (AVHRR) onboard polar-orbiting satellites. The daily CFC data, which represents the fraction of a grid cell covered by clouds, on a 0.25$^{\circ}$ global grid is utilized.

\section{Methods}

\subsection{Causal analysis}
In this study PCMCI+ is used for causal analysis. It is an advanced causal discovery algorithm specifically engineered to handle the complexities of Earth system data, such as strong autocorrelation and high-dimensional dependencies dynamics. Implemented via the Python package Tigramite, the method extends the original PCMCI framework to address a critical limitation in climate science: the presence of contemporaneous (zero-lag) causal links \citep{Runge_2020}.

The PCMCI+ structural discovery is supplemented with causal effect estimation via Wright’s path coefficients to move from a qualitative to a quantitative causal evaluation (see \citet{Fons_2023}). While PCMCI+ identifies the causal topology and filters out spurious correlations, it does not inherently reflect the physical magnitude of the feedbacks. By applying Wright’s path coefficients to the discovered graph, it is possible to quantify the actual sensitivity of the system. This dual approach allows us to distinguish between the structure and the physical strength of the coupling, providing a more granular assessment of how models simulate air-sea interactions. Here, standardized path coefficients are used to evaluate the coupling magnitude independently of the individual variables' underlying variability. For a more detailed description of the causal inference methods see Text S1.

For a sensible application of causal analysis algorithms the data needs to be preprocessed. As PCMCI+ underlies the assumption of, for instance, stationarity of the system, the data needs to be de-seasonalized and detrended. Since specifically mesoscale processes are targeted, 7-day averages of the daily data and a spatial Lanczos filter are used. The filtering is done by applying a 6x21$^{\circ}$ (latitude/longitude) window to extract the large-scale signal from the data. The low-pass filtered data is then subtracted from the unfiltered 7-day anomalies to yield the high-pass filtered (mesoscale) anomalies; similar to what has been done in, e.g., \citet{Maloney_2006}. Additionally, the CFC data is transformed to a logit distribution to make the anomalies symmetric around zero, for average cloud cover in the southern part of the area of interest often approaches 100 \%.

\subsection{Spatial analyses}
Since the applied causal analyses target the temporal domain, they are complemented with analyses of the inspected variables' spatial relations. One aspect of the mesoscale air-sea interactions is its influence on the distribution of heat, or other tracers as, for instance, carbon. Therefore, we also look at the spatial distribution of the eddy kinetic energy (EKE) as well as at meridional and zonal heat transport proxies. EKE and heat transport proxies are computed from the mesoscale SSH and SST anomalies. Furthermore, a metric that illustrates the efficiency of horizontal surface heat distribution (mixing) by mesoscale ocean eddies is analyzed: the sine of the angle between the gradient vectors of SSH and SST, meaning how perpendicular the geostrophic velocity vectors are to the SST gradient vectors. Thus, higher values go along with a higher cross-frontal (surface) heat transport. See Text S2 for the equations used in the calculations.

\section{Results}
\subsection{Causal analysis}
\subsubsection{Causal discovery}
\begin{figure}[ht]
\noindent\includegraphics[width=\textwidth]{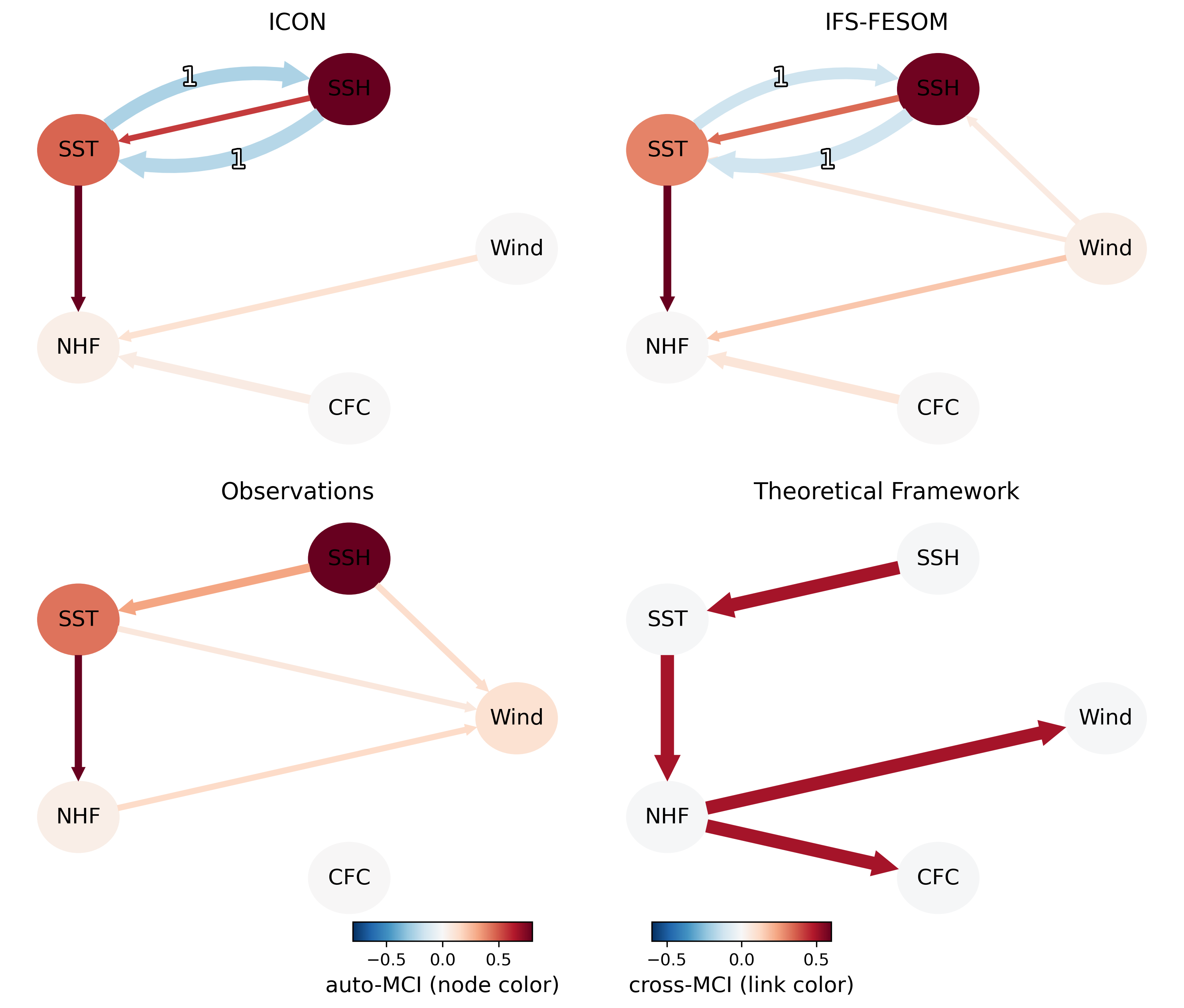}
\caption{Causal graphs discovered with PCMCI+. Only links with a cross-MCI values above 0.05 are shown for visibility. The graph in the lower right panel is the one expected from domain knowledge (e.g., \citet{Frenger_2013}). The width of the arrows indicate the number of sub-graphs the link was found in (see Text S1). Note the different scales of the colorbars and that the exact value and width of the lower right panels' arrows are arbitrary.}
\label{fig:causal_graphs}
\end{figure}

Figure~\ref{fig:causal_graphs} shows the causal graphs yielded by PCMCI+ alongside a graph expected from domain knowledge (see, e.g., \citet{Frenger_2013}). For the observations, PCMCI+ recovers the theoretical links except for NHF--CFC, which may reflect that the cloud response is spatially confined to regions of strong eddy activity (e.g., the Agulhas region) and therefore harder to detect robustly in a domain-mean causal graph. Here it should be considered that we use NHF, rather than turbulent heat flux, to capture the complete diabatic energy balance governing upper-ocean heat content and air–sea exchange. This includes radiative fluxes and enables the causal analysis to represent both ocean-driven turbulent forcing of clouds as well as radiative feedbacks on the surface heat budget. While this radiative component likely dilutes the apparent causal link from NHF to near-surface wind compared to turbulent heat flux alone, the link from CFC to NHF in the models could be interpreted as a dominant cloud-radiative control on the surface energy budget.

In the models, PCMCI+ yield a reversed direction for NHF--Wind in the models as well. Note that such orientation disagreements are not, by themselves, a proof of a physically reversed causality: in coupled ESM output they can also arise from temporal aggregation, limited sampling, and the discrete coupling strategy (e.g., sequential coupling and/or averaging over coupling intervals), all of which can bias lag attribution and directionality in causal discovery. Finally, the causal graphs for both models exhibit bidirectional negative lag-1 links between SSH and SST, indicating a damping of oceanic mesoscale anomalies that is absent in satellite observations.

For the causal effect estimation we impose the same physically motivated reference graph for \emph{all} datasets. This serves two purposes: (i) it yields like-for-like path coefficients that are directly comparable across observations and models, and (ii) it makes the interpretation explicit---a reported path coefficient quantifies the strength of coupling \emph{conditional on} the hypothesized direction and adjustment set implied by the reference graph, rather than reinterpreting each dataset on a different discovered topology. In the theoretical framework, the pathway SST--NHF--Wind represents both turbulent vertical momentum mixing and hydrostatic pressure-gradient adjustments, as both mechanisms require the surface heat flux to relay mesoscale SST anomalies to the marine atmospheric boundary layer. 

\clearpage

\subsubsection{Causal effect estimation}
\begin{figure}[ht]
\noindent\includegraphics[width=\textwidth]{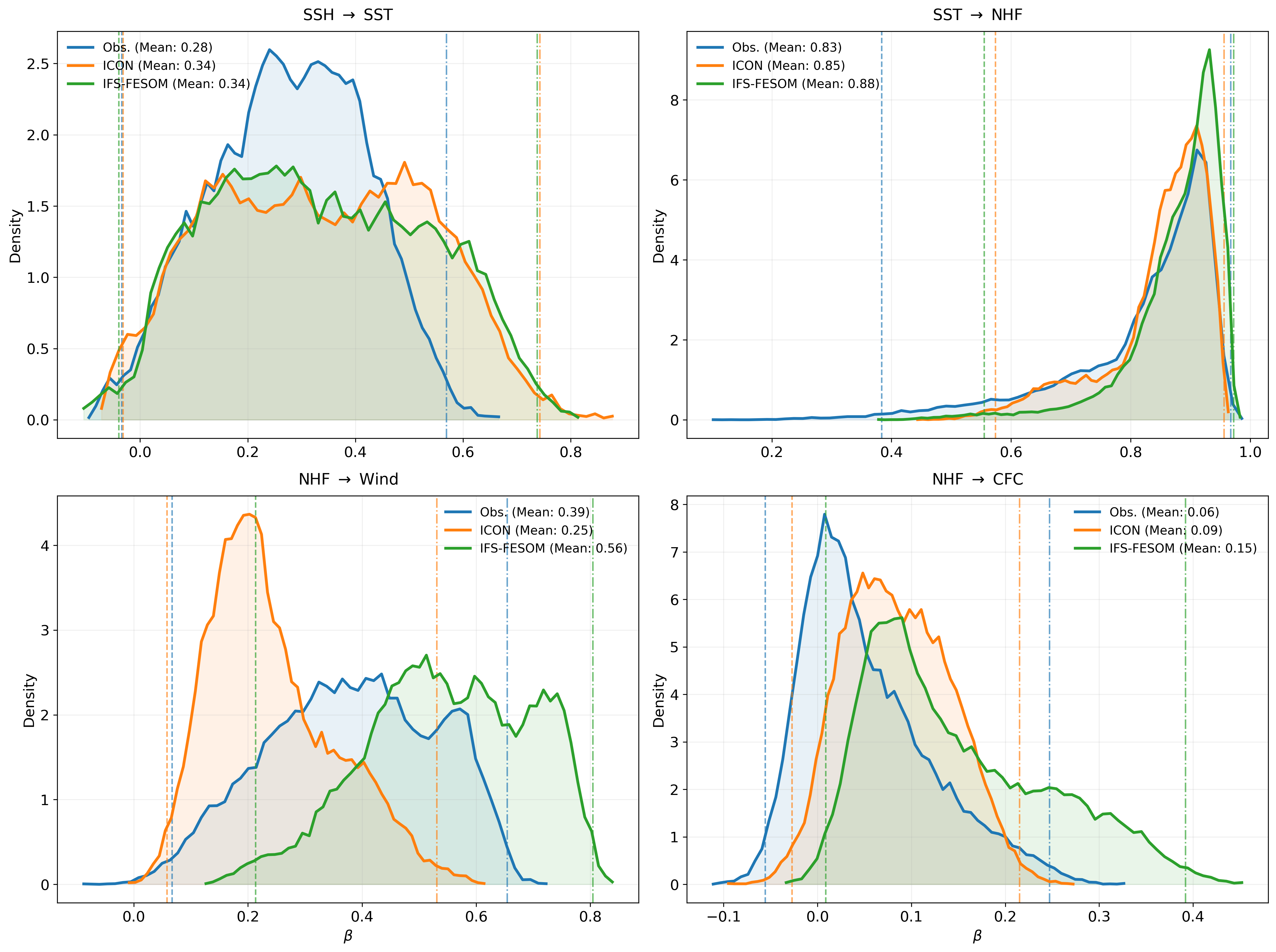}
\caption{Probability density distributions of the individual grid cells’ standardized Wright path coefficients ($\beta$). Note the different scales.}
\label{fig:causal_pdfs}
\end{figure}

In Figure~\ref{fig:causal_pdfs} the probability density functions (PDFs) of the individual grid cells' standardized Wright path coefficients are visualized for each dataset. The graphs for the paths SSH--SST as well as SST--NHF indicate that the models' ocean and atmosphere are more strongly coupled on the mesoscale than in the observations. While for the former link the distribution of the models contains more high values than the one of the observations, reflected in the higher 99th percentiles, the models exhibit distributions more similar to the observations for the latter link. However, looking at the 1st percentile values, it is visible that the observations have a much longer left tail, indicating the models are struggling to reproduce dynamics in which the mesoscale SST and NHF are only weakly coupled. Inspecting the PDFs of the path NHF--Wind path, considerable differences between the models are visible. While ICON shows a weakly coupled regime, IFS-FESOM's PDF has a shape similar to that of the observational PDF, but with a higher mean and 99th percentile. The main reason for this discrepancy is presumably the large wind speed bias in ICON (see Fig. S1), which leads to the mesoscale boundary layer perturbations’ imprint being diminished by the strong background wind. IFS-FESOM does not have this marked wind speed bias, and as such, perturbations are allowed to have a stronger influence on the wind speed anomalies than in the observations. As expected from the causal graphs, the NHF--CFC link is the weakest in all datasets. Though it is substantially stronger in IFS-FESOM, with a much more pronounced right tail. This might be related to the stronger coupling of mseoscale NHF and near-surface wind in IFS-FESOM, pointing to a stronger destabilizing effect of mesoscale ocean features on the atmospheric boundary layer.

The maps of the computed Wright coefficients for the NHF--CFC link also show a widespread positive bias for the models, while the observations show little influence of the NHF on CFC south of 45$^{\circ}$S (see Figures S2-S4), potentially related to the reversed direction of this link in the causal discovery graphs (see Fig. 1). The mapped Wright path coefficients of SST and NHF moreover reveal a positive coupling bias within the 50$^{\circ}$S–55$^{\circ}$S latitudinal band, characterized by elevated positive path coefficients in the models compared to satellite observations. This discrepancy may reflect a meltwater-driven shallow halocline in observations that isolates a thin mixed layer with low thermal inertia, limiting the capacity of SST anomalies to drive NHF, whereas an inaccurate representation of freshwater fluxes in the models could keep larger ocean volumes coupled to the surface.

\clearpage

\subsubsection{Spatial analyses}
\begin{figure}[ht]
\noindent\includegraphics[width=\textwidth]{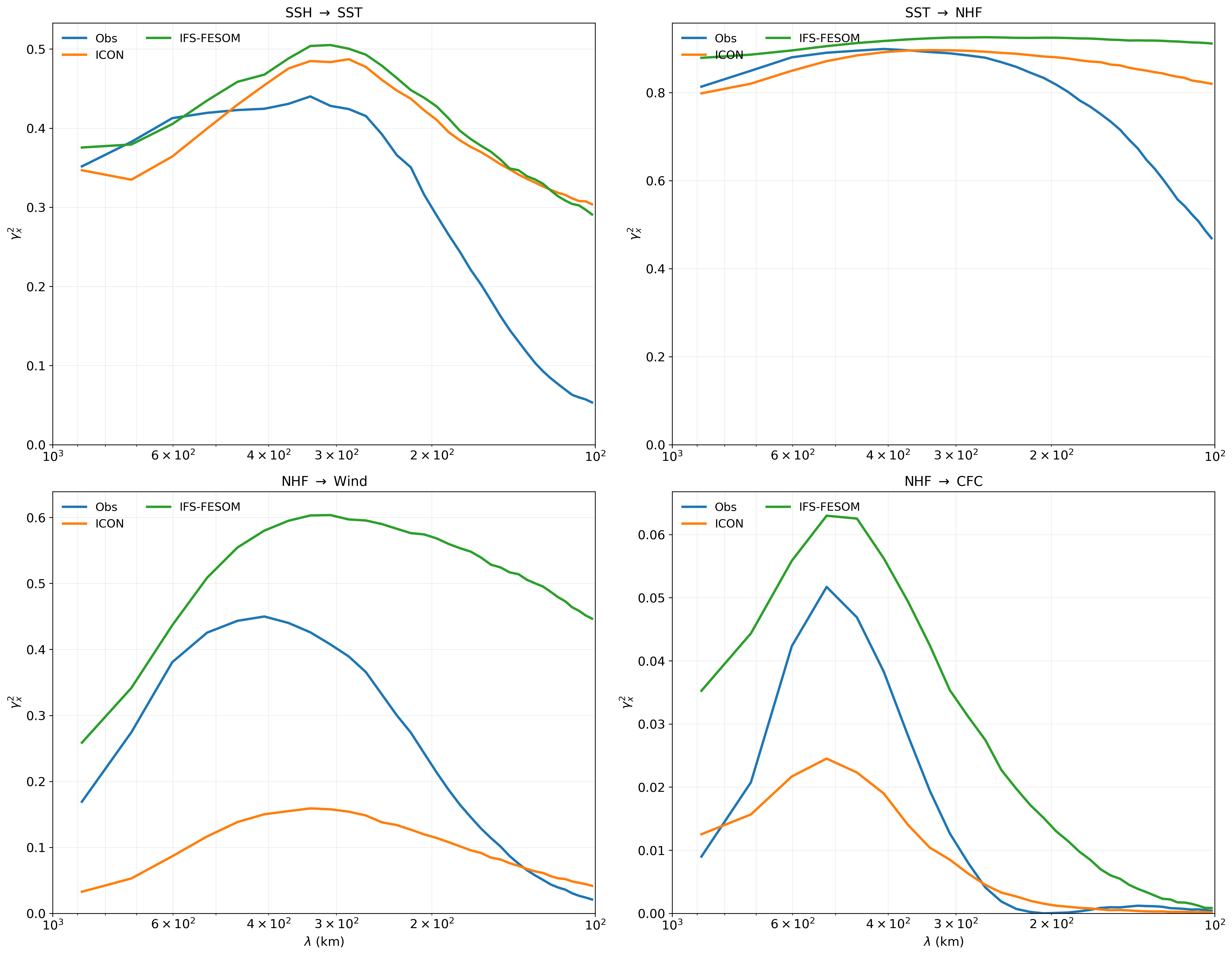}
\caption{Squared zonal spectral coherences for the variable pairs linked by the theoretical framework in Figure~\ref{fig:causal_graphs}. Note the different y-axis scales.}
\label{fig:spectral}
\end{figure}

Since the results of the causal analyses are based on time series, they are complemented by analyzing spatial relations between the variables linked in the causal graphs. Figure~\ref{fig:spectral} shows the squared zonal spectral coherence ($\gamma^2$) as a function of zonal \emph{wavelength} $\lambda$ (in km; equivalently, the inverse of zonal wavenumber). Interpreted this way, $\gamma^2$ is a scale-dependent spatial correlation: shorter wavelengths correspond to smaller spatial scales. The coherence is higher in the models for SSH and SST, and it diverges even more from the observations after the peak at $\lambda\approx$ 300--400\,km. This indicates that the variables are not only more tightly coupled in time compared to the observations, but also in space. The finding for SST and NHF is similar: in the models, essentially no decoupling towards shorter wavelengths occurs. It should be noted that the observations effective resolution plays a role here and the satellite products hence potentially underestimate the coupling at smaller scales. As expected from what was described for the causal analyses, the coherence of the NHF and wind speed is highest for IFS-FESOM and lowest for ICON, with the observations in between. Lastly, the coherence of NHF and CFC is low for all datasets, though IFS-FESOM exhibits the highest values, which also persist towards shorter wavelengths.

While Eddy Kinetic Energy (EKE) is lower for the models, the zonal heat transport proxy has a higher amplitude than in the observations (see Figure S5). The meridional heat transport proxy is also higher for IFS-FESOM between 35$^{\circ}$S and 40$^{\circ}$S, and it is highest for ICON south of 50$^{\circ}$S. This again points to the fact that the models' mesoscale SST and SSH anomalies are more strongly coupled than in the observational products, since while the models' EKE (amplitude of mseoscale SSH gradients) is lower than in the observations, it coincides more strongly with the SST anomalies. Here it is also notable that while ICON has a significant positive background wind speed bias, the model fails to surpass observational levels of EKE. This discrepancy indicates that the energy injected by the wind is not converted into dynamical mixing. 

Additionally, the time series of the eddy mixing efficiency are inspected (see Figure S6). The models display a much stronger seasonal cycle than the observations with winter peaks close to the observations and dropping mixing efficiency in summer. This summer minimum is caused by a geometric alignment between the flow and the thermal fields in the models. In a stable and shallow summer mixed layer, SST increasingly acts as a passive tracer that is strained by the geostrophically balanced eddy field. Mesoscale eddies stretch SST fronts along the isolines of SSH, apparently leading to a state where the gradients of SSH and SST become nearly parallel in the models. Mesoscale eddies' tracer transport effectiveness is limited by their geometric orientation \citep{Zhao}. In a truly turbulent regime, one might expect a higher degree of chaotic crossing of isotherms; however, the observed summer minima suggest a transition to a more constrained regime in the models. The summer lows suggest that the models overestimate the alignment of SSH and SST gradients, potentially due to an over-stabilized surface layer that suppresses the chaos of submesoscale instabilities. This has implications for the effective (surface) heat transport: it suggests that the low efficiency in the models acts as a seasonal bottleneck. 

Finally, we computed the ratio of the temporal standard deviation of the inspected variables for the models and the observations averaged over all grid cells, since the analyzed Wright path coefficients were standardized. We find that both models have a higher SST variance than the observations (ICON: 1.3 / IFS-FESOM: 1.4), but a lower one for SSH (both 0.9). The underestimated mesoscale SSH variability supports the notion that the models lack EKE. Combined with an overestimated SST variability, it suggests that the surface temperature overreacts to solar forcing, possibly due to a deficient transport of the incoming energy to the deeper ocean. ICON exhibits ratios for the heat flux and the wind below unity (both 0.9), while for IFS-FESOM the heat flux ratio is higher than unity (1.2) and the wind ratio equal to unity.

\section{Summary and Discussion}

Mesoscale-resolving Earth system models (ER-ESMs), such as ICON and IFS-FESOM, successfully reproduce the complex spatial morphology of ocean mesoscale features, yet this structural complexity does not necessarily imply dynamical fidelity. Our analysis reveals systematic discrepancies between the two models and satellite observations including EKE, higher SST variance, and stronger SST surface heat-flux coupling. These suggest that important processes governing upper-ocean variability and air--sea interactions remain inadequately represented, either in commonly used observational products or the high-resolution models. When it is assumed that the observations are closer to reality at the inspected scales, one aspect models might struggle with is vertical mixing. Although the models explicitly resolve mesoscale eddies, they remain unable to resolve much of the vertical exchange associated with submesoscale instabilities \citep{Ferrari_2011}. Insufficient vertical mixing may limit the downward redistribution of surface temperature anomalies, maintaining an overly shallow or strongly stratified mixed layer. The resulting reduction in effective upper-ocean heat capacity would increase the sensitivity of SST to atmospheric heat-flux perturbations, potentially contributing to the higher SST variance found in the simulations \citep{Takahashi}. At the same time, excessive explicit and implicit numerical dissipation may contribute to the underestimation of EKE by removing kinetic energy from the resolved mesoscale circulation \citep{Danilov_2019, Soufflet_2016}. These mechanisms affect different components of the upper-ocean energy budget, but together they could produce an ocean surface characterized by amplified thermal variability and weakened mesoscale circulation. However, their relative contributions cannot be established from the presented diagnostics alone.

Both models also exhibit pronounced seasonality in lateral surface eddy heat mixing efficiency, dropping substantially in summer as mesoscale SSH and SST fields become increasingly aligned geometrically. Under strong summer stratification, SST behaves more like a passive tracer strained along geostrophic streamlines (SSH contours), reducing cross-frontal mesoscale heat transport. While such alignment is physically plausible, its summer exaggeration in the models may indicate that processes capable of modifying this organization are insufficiently represented—specifically, unresolved submesoscale instabilities, ageostrophic cross-frontal motions, and vertical exchange. This summer mixing deficit may therefore stem from similar upper-ocean dynamical deficiencies driving the inflated SST variance, though confirming this link requires dedicated process-based diagnostics.

Moreover, observations exhibit stronger air–sea decoupling toward smaller spatial scales than the models. At finer scales, distinct atmospheric and oceanic dynamics govern motions that need not remain synchronized \citep{Augier_2013, Callies_2013}. Atmospheric turbulence and internally generated variability introduce fluctuations only weakly tied to underlying SST anomalies, weakening air–sea coupling across scales \citep{Edholm_2025, Laurindo_2022, Laurindo_2018}. Neither ER-ESM seems to fully capture this scale-dependent decoupling, instead maintaining stronger SST--NHF coupling than the satellite data. While inflated SST variance in both simulations likely amplifies the thermodynamic flux response, underestimated stochastic atmospheric variability and bulk flux parameterization biases may also contribute. The hypothesized model limitations could affect the evolution and persistence of ocean temperature anomalies, including marine heatwaves, which depend on atmospheric forcing, ocean heat transport, and air–sea feedbacks. More broadly, internally generated fluctuations influence climate variability, predictability, and regime transitions \citep{Romanou_2025, Berner_2017, Franzke_2014, Flohn_1986}. Whether overly tight air-sea coupling systematically biases extreme-event statistics or climate predictability remains an important question for future work.

The interpretation of these discrepancies nevertheless requires consideration of uncertainties in the observational products. Satellite-derived and gridded datasets undergo processing procedures (e.g., spatial interpolation) that effectively filter variability at small spatial and temporal scales. Consequently, part of the apparent overestimation of SST variance in the models may reflect observational smoothing rather than exclusively a model deficiency, although regridding the model fields to 0.25\({}^{\circ }\) also introduces some spatial smoothing. Moreover, because SSH, SST, wind, NHF, and CFC come from separate satellite sensors with distinct smoothing and independent retrieval errors and noise, spectral coherence is likely artificially depressed at smaller scales. Future work could either sample model fields along satellite swaths to produce observation-like output or leverage higher-resolution observations (e.g., wide-swath altimetry) to enhance the evaluation of mesoscale and submesoscale coupling.

Taken together, our findings highlight the need to further investigate whether resolving ocean mesoscale eddies alone is sufficient to ensure a realistic representation of mesoscale dynamics and air--sea interactions. We hypothesize that improvements in vertical mixing, unresolved subgrid motions, and kinetic-energy dissipation are needed alongside higher model resolutions. One promising approach is applying scale-aware stochastic parameterizations to capture the influence of unresolved processes on resolved oceanic and atmospheric variability. While the importance of stochastic forcing in climate dynamics has been recognized for decades \citep{Hasselmann_1976, Frankignoul_1979}, its implementation in Earth system models remains challenging \citep{Christensen_2024}. Established atmospheric schemes, such as Stochastically Perturbed Parameterization Tendencies (SPPT) and Stochastic Kinetic Energy Backscatter (SKEBS), illustrate how unresolved variability and energy transfers can be represented statistically \citep{Storto_2021}, while recent stochastic ocean energetics and air--sea coupling schemes offer further avenues \citep{Wu_2026, Agarwal_2023, Bagaeva_2024, Bagaeva_2025}. Machine learning could complement these efforts by enabling flow-dependent parameterizations that adapt to local stratification, mesoscale activity, and atmospheric conditions \citep{Eyring_2024, Behrens_2025}. Ultimately, next-generation eddy-resolving ESMs must not only reproduce the spatial structure of ocean eddies but also faithfully represent their energetics, interactions with unresolved turbulence, and coupling with the atmosphere. These advances require refined diagnostics and next-generation high-resolution satellite observations for further evaluation.

\section*{Open Research Section}
The historical model simulations conducted within the EERIE project can be found at the World Data Center for Climate (ICON: \citet{Kroeger_2026}, IFS-FESOM: \citet{Ghosh_2025}). The observational data can be found at: heat flux and sea surface temperature: \citet[][doi: 10.20783/DIAS.612]{Tomita_2021}, wind speed: \citet[][doi: 10.5067/CCMP-6HW10M-L4V31]{RSS_CCMP_2026}, sea surface height: \citet[][doi: 10.48670/moi-001489]{Copernicus_Marine_Service_2023}, cloud fractional cover: \citet[][doi: 10.5194/essd-15-4901-2023]{Karlsson_Dataset_2023}. The Tigramite package (https://github.com/jakobrunge/tigramite/) was used in version conda version 5.2.9.3. The code for the causality analysis and the other analyses/plotting can be found on zenodo (doi: 10.5281/zenodo.24746932).

\section*{Conflict of Interest declaration}
The authors declare there are no conflicts of interest for this manuscript.

\acknowledgments
This work was supported by the "European Eddy-RIch ESMs (EERIE)" project (Grant Agreement No. 101081383) funded by the European Union. VE was additionally supported by the Deutsche Forschungsgemeinschaft (DFG) through the Gottfried Wilhelm Leibniz Prize awarded to VE (reference no. EY 22/2-1). KW was additionally supported by the Collaborative Research Centre TRR 181 “Energy Transfers in Atmosphere and Ocean” (Grant No. 274762653) funded by the DFG. This work used resources of the Deutsches Klimarechenzentrum (DKRZ) granted by its Scientific Steering Committee under project IDs bd1083 and bd0854. We would like to thank our colleague Evgenia Galytska for fruitful discussions on matters related to this work.


%
\bibliography{agusample}
%


%
%
%
%
%

%
%

\clearpage
\section*{Supplementary Information}

\noindent\textbf{Text S1: Description of causal analysis algorithms}

The PCMCI+ algorithm consists of three phases. In the first stage, known as the PC1 phase, the algorithm performs a series of iterative conditional independence tests to identify a "super-set" of potential causal parents for every variable, effectively reducing the dimensionality of the problem by filtering out irrelevant predictors. This is followed by the MCI phase, which conducts the final causal discovery by testing the independence between variables while conditioning on the specific parent sets identified in the first stage. This scheme allows the MCI test to effectively "neutralize" the effects of autocorrelation and indirect links, ensuring that only true direct causal relationships are retained \citep{Runge_2019}. In a last step, PCMCI+ identifies the direction of contemporaneous (zero-lag) links by applying a set of orientation rules that leverage the discovered lagged causal structure. It specifically checks for independence between variables while conditioning on their respective lagged parent sets; if a link persists at lag zero, the algorithm uses the asymmetry of these conditioning sets and the absence of certain cycles to orient the edge. This process ensures that fast physical processes, which appear simultaneous in coarse climate data, are assigned a direction that is logically consistent with the surrounding temporal dynamics and the principle of non-cyclic causal flow \citep{Runge_2020}.

The PCMCI+ algorithm requires the selection of several key parameters to ensure the physical validity of the identified causal links. The significance threshold ($\alpha_{pc}$) may be adjusted to account for the tradeoff between discovering weak physical signals and minimizing false positives. It is set to 0.025 in this study. The maximum lag ($\tau_{max}$) is a parameter chosen based on the expected memory of the studied process, which we chose as 1 week here. Additionally, the choice of the conditional independence test defines the nature of the relationships detected. To ensure the statistical reliability of the identified links, we utilize \textit{RobustParCorr} as the conditional independence test within the PCMCI+ framework. This approach enhances the standard partial correlation method by transforming variables to the standard normal marginals making it robust to outliers and non-Gaussian distributions common in climate variables. By focusing on the monotonic relationships rather than raw magnitudes, \textit{RobustParCorr} prevents extreme events or model-specific numerical noise from distorting the causal graph. This provides a more stable and physically consistent estimation of dependencies, allowing for a rigorous comparison between model simulations and observational datasets avoiding issues caused by heavy-tailed data or non-Gaussian distributions.

In order to study mesoscale processes with the causal analysis we do not follow the standard approach of using a single (area-averaged) time series for a large area, since this is practically a low-pass filter. Instead, we follow the approach of utilizing multiple datasets \citep{Ganesh_2023}. This means, we leverage the information of each individual grid cell, but aggregate this information back to one causal graph in the end. For the aggregation of the information of each individual grid cell we take the following approach: First, the grid cells are concatenated into 256 distinct, spatially coherent boxes. For each box \textit{MultiData}-PCMCI+ is run such that every grid cell within the box is taken into account to infer its causal graph. This works well, as individual grid cells are too noisy, and running PCMCI+ on them individually results in unsound individual graphs. Moreover, running \textit{MultiData}-PCMCI+ at once with each grid cell treated as an individual dataset is much more computationally expensive than running it in parallel for each concatenated box. Finally, this approach is robust, since it does not treat every individual grid cell as a representation of the whole area of interest, but of the individual boxes. This ensures that regional differences in air-sea coupling can be better captured by the algorithm. Our approach can also be seen as a kind of bootstrapping in the spatial domain, instead of in the temporal domain as in \citet{Debeire_2024}. Ultimately, the individual boxes' graphs are aggregated to one final graph. This is done by including links based on majority voting; a link is included if it appears in more than half of the generated graphs. This yields another metric, which is the width of the links in the aggregated graph, based on the number of individual graphs the link appears in. Note that actually less than 256 graphs are computed, since grid cells featuring sea ice cover are neglected. 

We then calculate standardized path coefficients for every grid cell based on the graph we obtained from the PCMCI+ algorithm and domain knowledge. Since all variables in the causal graph we use for the effect estimation (see Figure 1) only have one other variable as a causal driver (parent), in addition to their own autocorrelation, the path coefficient can be thought of as a correlation coefficient which is corrected for autocorrelations. More details on the method for calculating the Wright path coefficients are given in \citet{Fons_2023}.

\clearpage

\noindent\textbf{Text S2: Description of spatial analysis methods}

Here, we compute the time-averaged spectral coherence of variable pairs linked by the causal graph we discovered as follows:

\begin{equation}\label{eq:coherence}
    \gamma^2(k_x, k_y) = \frac{|S_{XY}(k_x, k_y)|^2}{S_{XX}(k_x, k_y) S_{YY}(k_x, k_y)} \tag{S1}
\end{equation}

Where $S_{XY}$ is the cross-spectral density of variables $X$ and $Y$, $k_x$ and $k_y$ are the zonal and meridional wavenumbers, and $S_{XX/YY}$ the spectral densities. 

The EKE is computed as:
\begin{equation}
    u' = -\frac{g}{f} \frac{\partial \eta'}{\partial y} \tag{S2}
\end{equation}
\begin{equation}
    v' = \frac{g}{f} \frac{\partial \eta'}{\partial x} \tag{S3}
\end{equation}
\begin{equation}
    EKE = \frac{1}{2} \left( u'^2 + v'^2 \right) \tag{S4}
\end{equation}

Where $g$ is the gravitational acceleration, $f$ the coriolis parameter, and $\eta'$ are the mesoscale SSH anomalies.

Zonal and meridional heat transport (ZHT/MHT) proxies are computed as:
\begin{equation}
    ZHT = \rho c_p \overline{u' T'} \tag{S5}
\end{equation}
\begin{equation}
    MHT = \rho c_p \overline{v' T'} \tag{S6}
\end{equation}

Where $\rho$ is a constant density (1025 $kg \ m^{-3}$), $c_p$ the heat capacity of water (3990 $J \ kg^{-1} \ K^{-1}$), and $T'$ are the mesoscale SST anomalies.

The surface heat mixing efficiency is calculated as:
\begin{equation}
\cos\theta = \frac{\nabla \eta' \cdot \nabla T'}{\|\nabla \eta'\| \|\nabla T'\|} \tag{S7}
\end{equation}
\begin{equation}
E_m = 1 - \cos\theta = |\sin\theta| \tag{S8}
\end{equation}

\clearpage

\clearpage



\begin{figure}
\noindent\includegraphics[width=450px,height=600px]{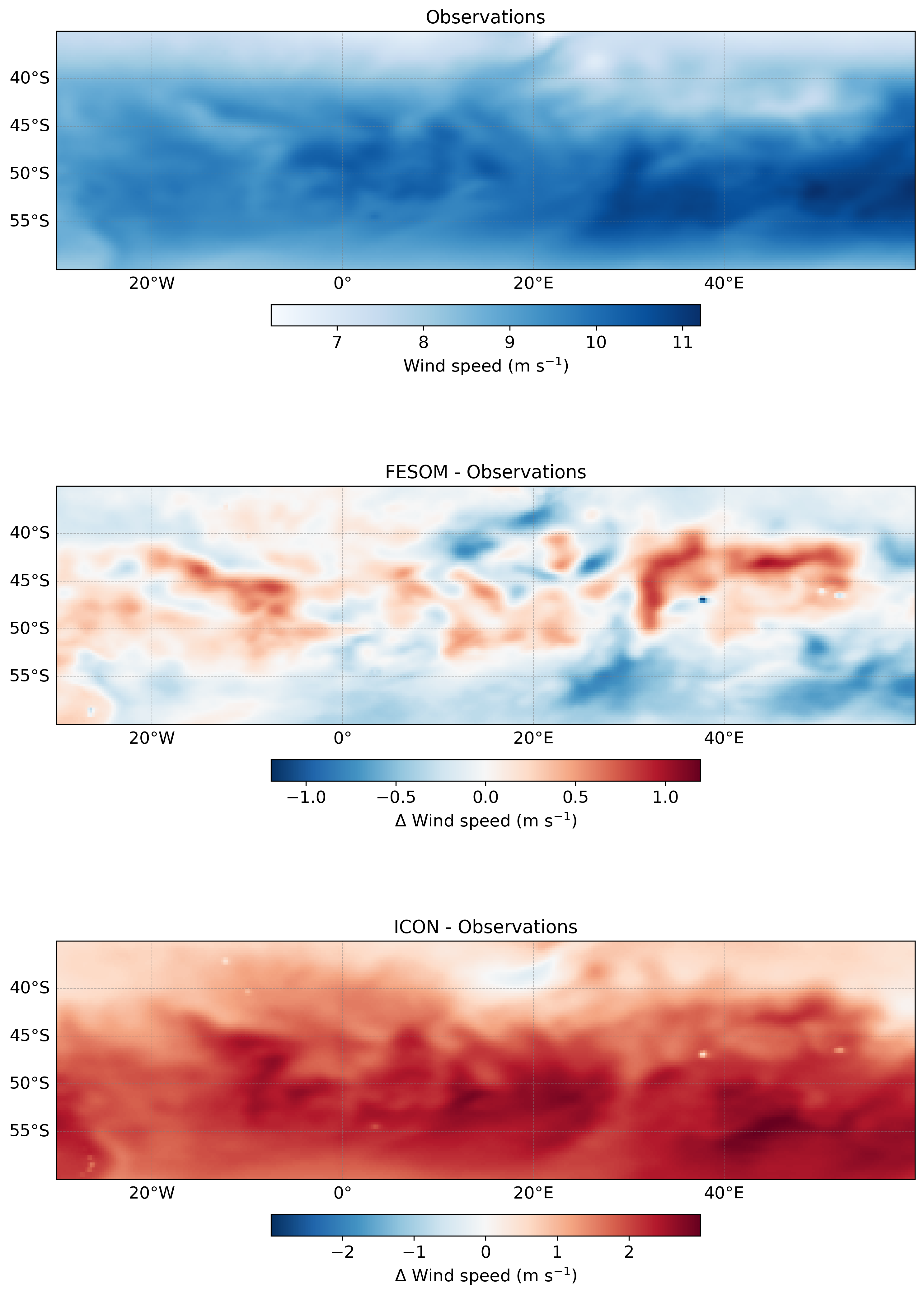}
\caption{Maps of the average near-surface wind speed derived from satellite observations and the bias of the models. Note the different scales of the colorbars.}
\label{fig:map_wind}
\end{figure}

\begin{figure}
\noindent\includegraphics[width=\textwidth]{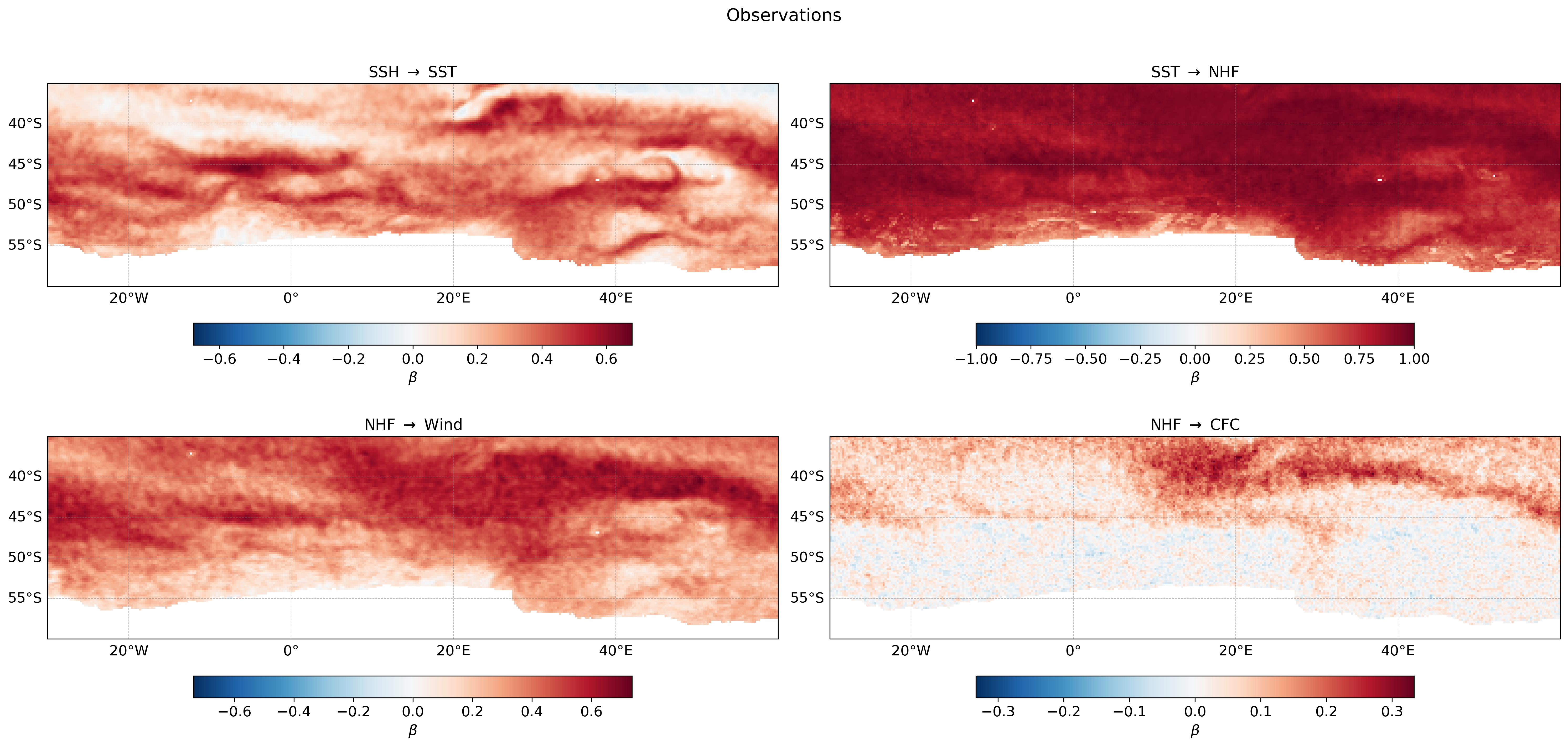}
\caption{Map of the standardized Wright path coefficients ($\beta$) for the observations. Note the different scales of the colorbars.}
\label{fig:map_obs}
\end{figure}

\begin{figure}
\noindent\includegraphics[width=\textwidth]{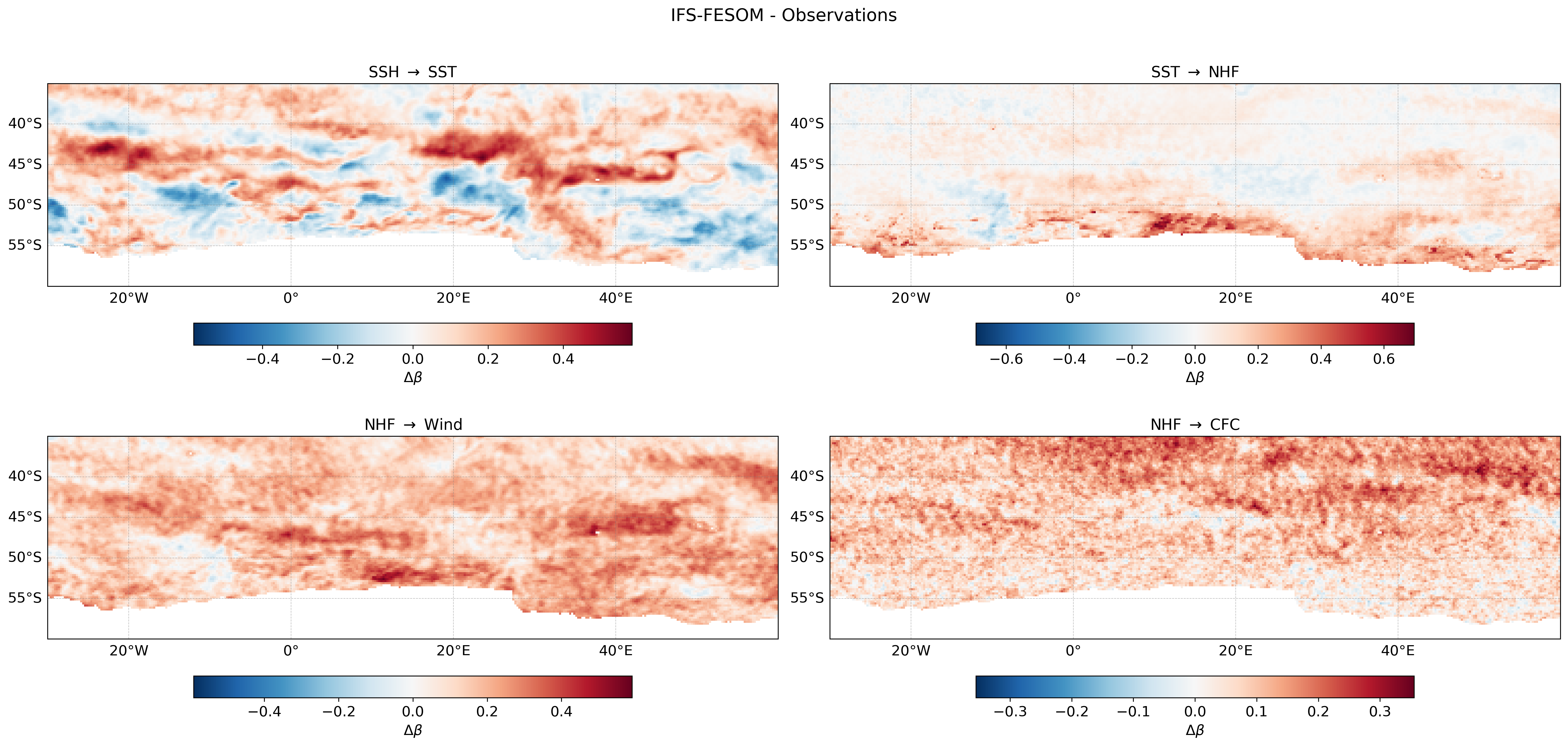}
\caption{Map of the standardized Wright path coefficients’ bias ($\Delta\beta$) for IFS-FESOM. Note the different scales of the colorbars.}
\label{fig:map_fesom}
\end{figure}

\begin{figure}
\noindent\includegraphics[width=\textwidth]{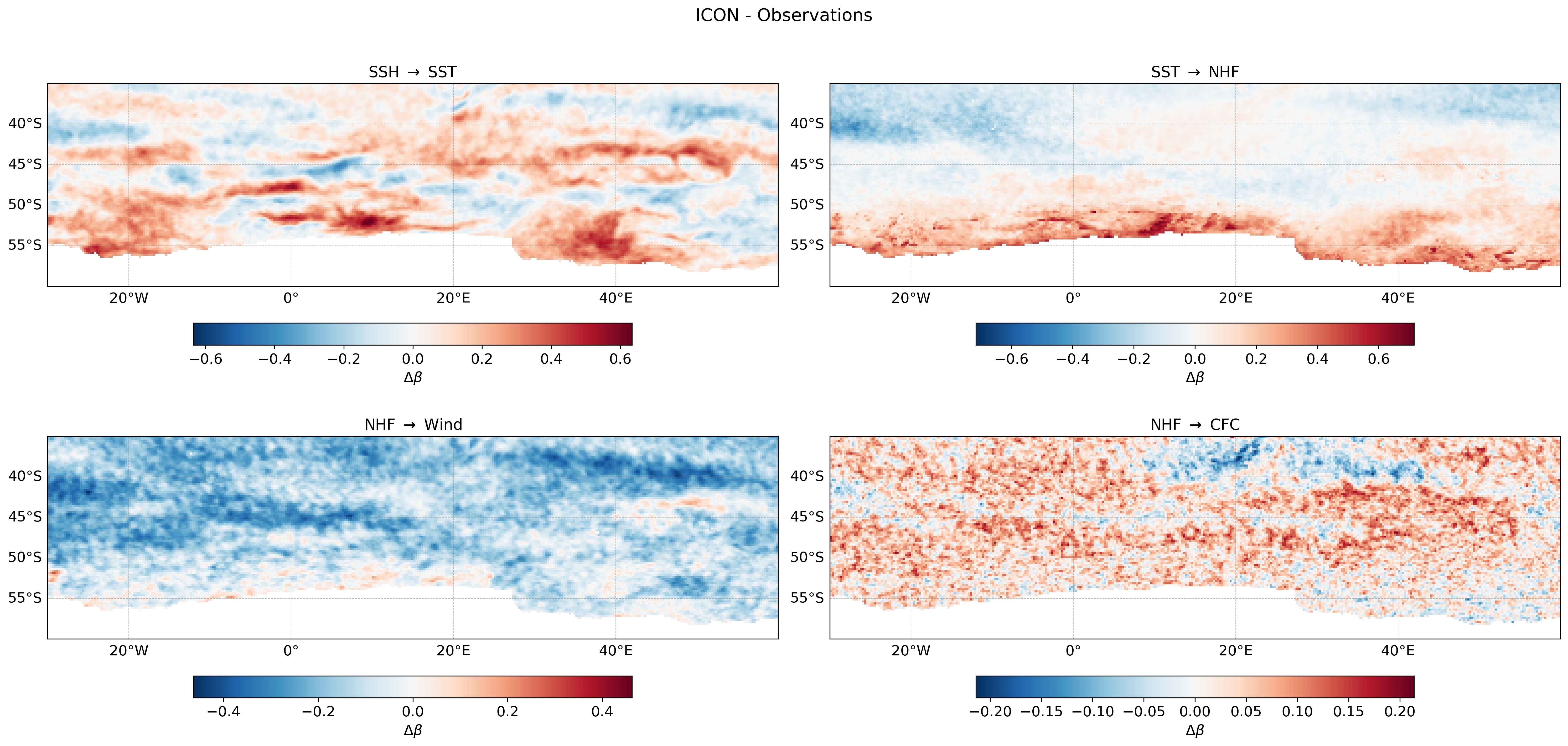}
\caption{Map of the standardized Wright path coefficients’ bias ($\Delta\beta$) for ICON. Note the different scales of the colorbars.}
\label{fig:map_icon}
\end{figure}

\begin{figure}
\noindent\includegraphics[width=\textwidth]{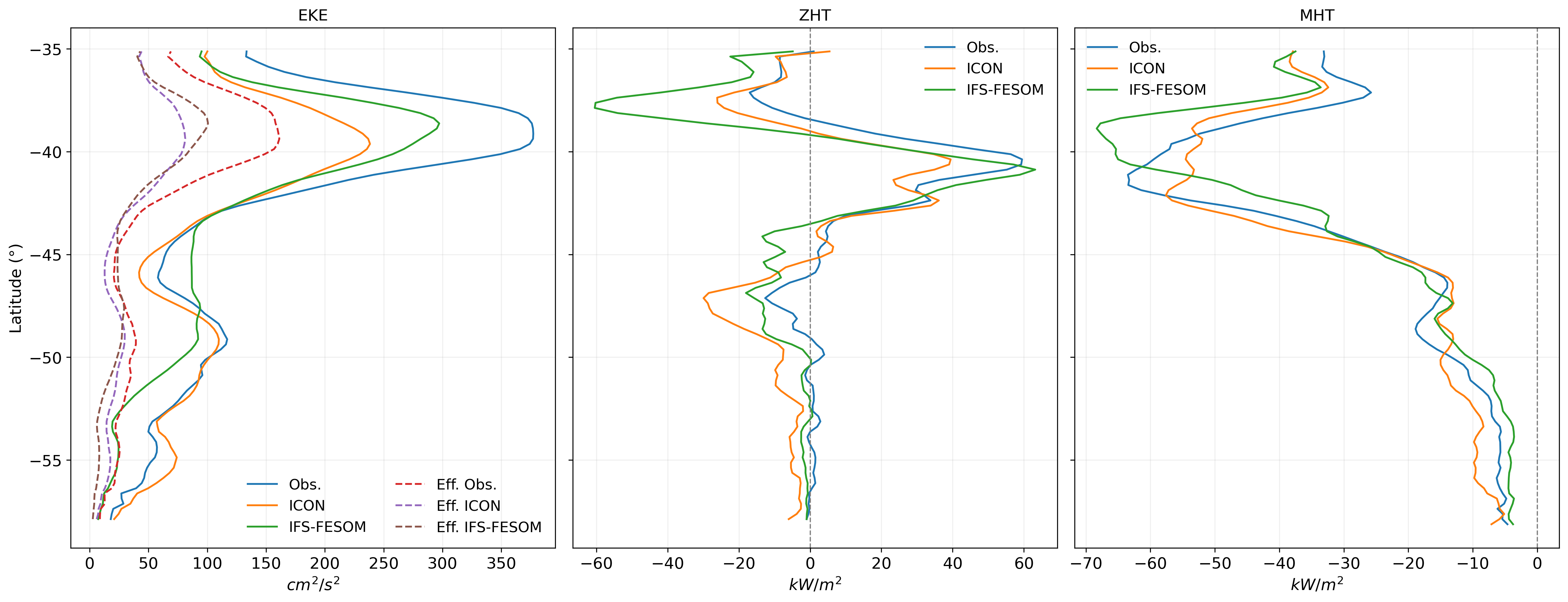}
\caption{Zonal means of eddy kinetic energy (EKE), efficient EKE (Eff.), and zonal/meridional heat transport proxies (ZHT/MHT). Efficient EKE is the EKE multiplied by surface heat mixing efficiency ($E_m$). See Text S2 (Equations S2-S8) for how the metrics were derived.}
\label{fig:eke_hts}
\end{figure}

\begin{figure}
\noindent\includegraphics[width=\textwidth]{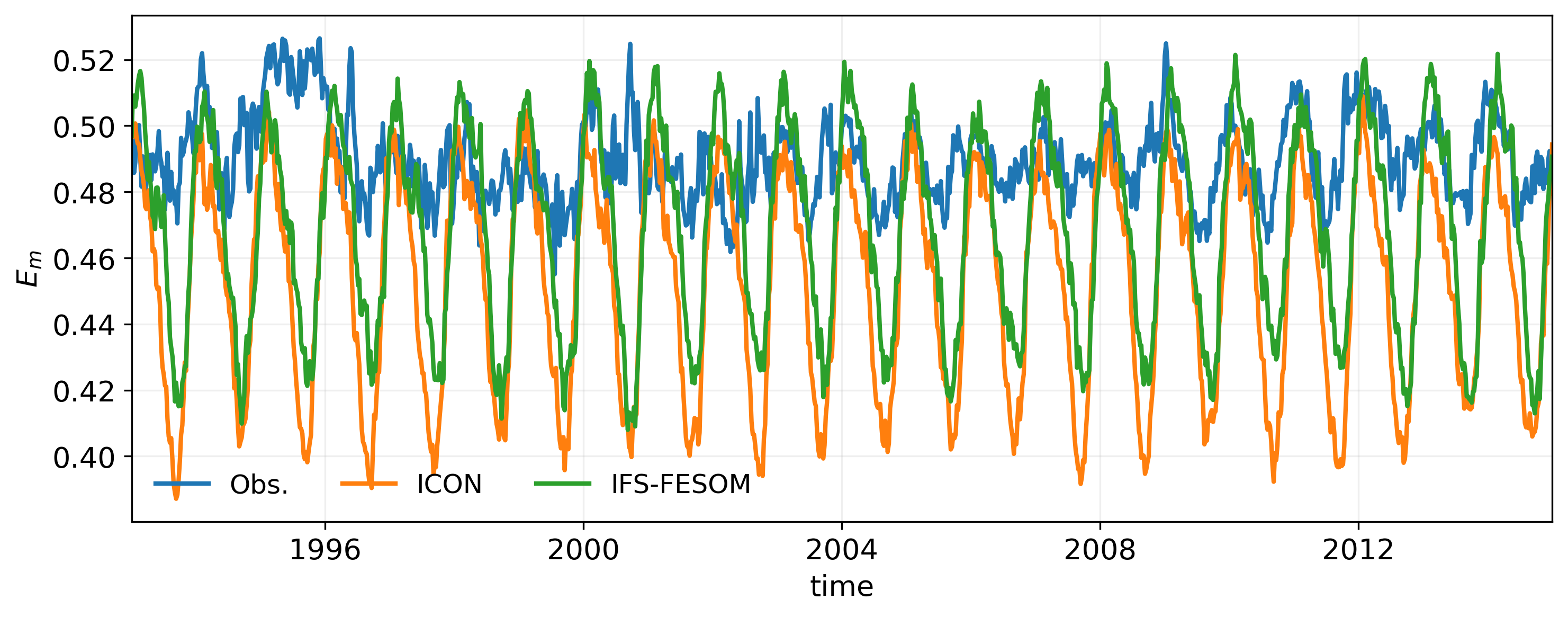}
\caption{Timeseries of eddy surface heat mixing efficiency. See Text S2 (Equations S7-S8) for the derivation.}
\label{fig:mixinf_efficiency}
\end{figure}

\clearpage

\begin{table}[ht]\label{tab:data}
\centering
\caption{Overview of observational datasets and EERIE model simulations used in this study. All datasets not on a 0.25$^{\circ}$ grid were regridded to such.}
\label{tab:data_summary}
\begin{tabular}{@{}llp{4.5cm}p{3cm}@{}}
\textbf{Variable} & \textbf{Source / Model} & \textbf{Spatial res.} & \textbf{Temp. Res.} \\ 
\multicolumn{4}{l}{\textit{Observations}} \\
Sea Surface Temperature & J-OFURO3 v1.1 & 0.25$^{\circ}$  & Daily \\
Net Heat Flux & J-OFURO3 v1.1 & 0.25$^{\circ}$  & Daily \\
Wind Speeds & CCMP v3.1 & 0.25$^{\circ}$  & Daily \\
Cloud Cover Fraction& CLARA-A3 (CM SAF) & 0.25$^{\circ}$  & Daily  \\
Sea Surface Height & CMEMS & 0.125$^{\circ}$  & Daily \\ \\
\multicolumn{4}{l}{\textit{Model simulations}} \\
all above & ICON & atm.: $\sim$10 km (R2B8) \newline oce.: $\sim$5 km (R2B9) & Daily \\
all above & IFS-FESOM & atm.: $\sim$9 km (Tco1279) \newline oce.: $\sim$5-9 km (NG5) & Daily \\
\end{tabular}
\end{table}

\end{document}